# Polar Order and Chiral Modulations in Nematics

**Edward T. Samulski [1,*], Alexandros G. Vanakaras [2] and Demetri J. Photinos [2]**

[1] Department of Chemistry, University of North Carolina, Chapel Hill, NC 27599-3290, USA.
[2] Department of Materials Science, University of Patras, 26504 Patras, Greece; a.g.vanakaras@upatras.gr; photinos@upatras.gr
[*] Correspondence: et@unc.edu

**Abstract**

The only experimentally established nematic phase showing molecular length-scale modulations is locally biaxial and polar. The modulation, consisting of roto-translation along a fixed axis to which the polar direction remains perpendicular, generates form chirality. For achiral constituent molecules, chiral domains of opposite handedness are thermodynamically equivalent. The phase is observed in thermotropic liquid crystals, in which case the modulation periodicity is on the nanoscale, as well as in lyotropic systems of curved-rod particles, with the modulation periodicity set by the particle dimensions. Molecular theory and simulations confirm that nanoscale polar-twisted order is a consequence of molecular packing, not a spontaneous continuum elastic deformation. The polar-twisted nematic ($N_{PT}$) model successfully describes the nano-modulated nematic. The distinction between modulations driven by packing entropy, and longer-wavelength director distortions governed by nematic elasticity is discussed. The misidentification of the nano-modulated nematics as states of spontaneous elastic twist and bend deformations in a locally uniaxial nematic phase ($N_{TB}$) is emphasized. Continuum elasticity instead operates on the resulting $N_{PT}$ structure to produce a hierarchy of larger microscale chiral superstructures.

---

## 1. Spatially Modulated Liquid Crystals.

The defining characteristic of liquid crystals (LCs) is the combination of fluidity with long range molecular ordering [1]. Fluidity in LCs is more restricted in some directions than in others and the molecular order is either purely orientational (nematics) or combined with positional order, manifested as periodic configurations of the molecular positions in one (smectic) or two (columnar) dimensions in space. The repetition lengths of the resulting density modulations are on the order of molecular dimensions and are accompanied either by uniform orientational order as, for example, in the smectic A phase and the synclinic smectic C, or by variations of the orientational order from layer to layer, as in the anticlinic smectic C (Fig.1). Historically, the anticlinic smectic C phase (fig. 1 right) would be, in current terminology, the first known example of LC phase showing nano-modulated orientational ordering. Packing constraints together with translation entropy are the primary drivers in smectic 1D density modulation as illustrated in the landmark work by D. Frenkel and coworkers in the late 1980s [2–4]. They showed that monodisperse, hard spherocylinders having a sufficient aspect ratio can spontaneously form $S_A$ phases through excluded-volume interactions alone. No attractive intermolecular forces, molecular flexibility, polydispersity or distinct segregated chemical constitutions are required, although each of these attributes can influence the tendency for layering as well as the motifs of molecular organization within and across the layers.

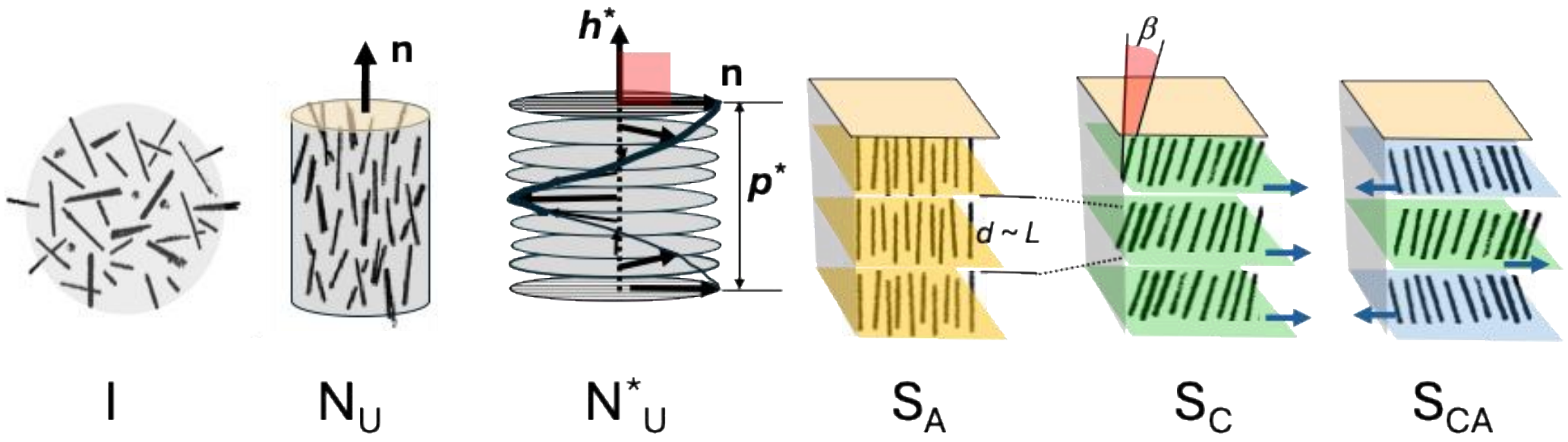

**Figure 1. Polymorphs of calamitic liquid crystals.** From left to right; Isotropic; uniaxial nematic; chiral nematic with helix axis $\boldsymbol{h}^*$ normal to the director $\boldsymbol{n}$ and pitch $p^*$; smectic A with layer spacing $d \sim L$, the molecular length; synclinic smectic ($d \approx L\cos\beta$, where $\beta$ is the tilt angle); anticlinic smectic C (the tilt angle changes sign from layer to layer).

Nematics, on the other hand, are LCs with uniform distribution of the molecular positions, i.e. no density modulations. In principle they can show orientational order of various symmetries (uniaxial, biaxial, polar…) but historically the uniaxial apolar nematic, $\mathrm{N_U}$, and its chiral version, $\mathrm{N_U^*}$, were the first, and until recently, the only nematic polymorphs verified experimentally.

## 2. Elastic deformations in uniaxial nematics.

The uniaxiality of the $\mathrm{N_U}$ means that at any point $X,Y,Z$ within the phase the molecules are preferentially aligned along a single direction, denoted by the unit vector $\mathbf{n}(X,Y,Z)$, the “director”, which is an axis of full rotational symmetry; equivalently, the local distribution of molecular orientations and positions is invariant with respect to rotations about **n**, signifying that the probability distribution of any molecular segment, *s*, whose direction is described by one or more unit vectors **s** , depends only on its projection onto the director: $f(\mathbf{r}_s,\hat{\mathbf{s}}) = \rho_s f(\mathbf{n}\cdot\hat{\mathbf{s}})$. The apolarity means that the directions **n** and -**n** are physically indistinguishable, implying invariance of the molecular distribution with respect to director inversions. In short, the local symmetry of the phase is $\mathrm{D}_{\infty h}$ about the director **n.**

In an unperturbed state of the $\mathrm{N_U}$ phase, the director has a unique constant direction throughout the spatial extent of the phase. In an elastic continuum description of the $\mathrm{N_U}$ phase, deviations from the uniform-**n** “ground state” elevate the free energy of the system. According to the Frank-Oseen theory of nemato-elasticity [1,5,6], the only contributions to the elastic free energy that are compatible with the local $\mathrm{D}_{\infty h}$ symmetry of the $\mathrm{N_U}$ phase are

$$
\begin{aligned}
F_{el} = {} & \frac{1}{2}K_1(\nabla\cdot\boldsymbol{n})^2 + \frac{1}{2}K_2[\boldsymbol{n}\cdot(\nabla\times\boldsymbol{n})]^2 + \frac{1}{2}K_3[\boldsymbol{n}\times(\nabla\times\boldsymbol{n})]^2 + \\
& \frac{1}{2}K_4\nabla\cdot[\boldsymbol{n}(\nabla\cdot\boldsymbol{n}) + \boldsymbol{n}\times(\nabla\times\boldsymbol{n})] + \frac{1}{2}K_{13}\nabla\cdot[\boldsymbol{n}(\nabla\cdot\boldsymbol{n})] \ .
\end{aligned}
\tag{1}
$$

Here the elastic constants $K_1, K_2, K_3$ correspond to the three sustainable bulk deformations, namely, splay, $\boldsymbol{s} = \boldsymbol{n}(\nabla\cdot\boldsymbol{n})$, twist, $t = \boldsymbol{n}\cdot(\nabla\times\boldsymbol{n})$, and bend $\boldsymbol{b} = [\boldsymbol{n}\times(\nabla\times\boldsymbol{n})]$. The $K_4, K_{13}$ (often referred as saddle-splay ($K_{24}$) and mixed splay–bend, respectively) correspond to “surface” contributions and become significant for certain types of boundary conditions. The continuum description is, of course, only valid for deformations over length scales much larger that the molecular dimensions. The free energy in eq(1) is based on the assumption that the deformations are too small to disturb the local symmetry of the molecular ordering or its quantification (order parameters); only the direction of the symmetry elements (here the director $\boldsymbol{n}$) changes in space. This description has provided very successful explanations of a variety of phenomena involving the elastic response of the $\mathrm{N_U}$ phase to various external stimuli (electric and magnetic fields, surface anchoring…) with deformations in the range of $\mathrm{\mu m}$ and above. To date, the Frank-Oseen formulation of the continuum description has been the primary design tool for most of the technological applications of nematics [7]. It has also been applied successfully to the Smectic-A phase, where the local orientational order symmetry is compatible with the $\mathrm{D}_{\infty h}$ implied in eq(1), subject, however, to the additional constraints imposed by layer spacing. Thus, imposing strict invariance of the layer spacing rules out any continuous twist deformation of the director.

## 3. Spontaneous elastic modulations in uniaxial nematics.

Clearly, the lowest free energy state according to eq(1) is a state of constant, position-independent, direction of $\boldsymbol{n}$, i.e., of vanishing splay, twist and bend. This is where $\mathrm{N_U}$ differs from $\mathrm{N_U^*}$ (also known as a cholesteric nematic): If the molecules forming the phase are chiral, then an additional contribution representing the twist-chirality coupling, of the form $tc^*$, becomes allowable, where $c^*$ is a pseudoscalar (changes sign with mirror reflection) that conveys the chirality of the molecular interactions and depends on temperature. Inclusion of this coupling changes the contribution of the twist deformation in eq(1) to $[\boldsymbol{n} \cdot (\nabla \times \boldsymbol{n}) - t_0]^2$, where $t_0 = -c^* K_2$. This renders the state of lowest free energy one of constant twist deformation $t_0$. A spontaneously twisted state is one wherein the director roto-translates remaining perpendicular to a fixed direction, thus undergoing a one-dimensional helical modulation (see figure 1) of constant pitch $p^* = 2\pi/t_0$.

The Frank-Oseen elasticity theory provides a simple, clear, and successful description of the $\mathrm{N_U^*}$ phase, with typical pitch lengths in the range of optical wavelengths or higher. The elasticity based helical modulation is considered “soft,” in the sense that the helix can be readily modified or completely unwound in favour of a higher energy uniform director state by the application of moderate electric or magnetic fields. Careful distinction should be made here between the local symmetry of the phase (uniaxial and apolar with symmetry axis $\boldsymbol{n}$) and the symmetry of the orientational order modulation (roto-translation with a fixed helix axis).

Early attempts to model spatial deformations of the cholesteric ($\mathrm{N_U^*}$) helix axis relied on de Gennes' elegant analogy mapping the pseudo-layered structure of the $\mathrm{N_U^*}$ phase onto a smectic-A liquid crystal [1]. Under this framework, macroscopic deformations are strictly constrained by a constant pseudo-layer spacing ($d = p^*$) and rigid local orthogonality between the helix axis and the director. More recently, advanced geometric elasticity frameworks and continuum field theories have emerged to overcome these constraints, enabling the description of the exceptionally rich 3D topological structures of $\mathrm{N_U^*}$ fluids [8–10].

The idea of introducing coupling contributions between elastic deformations and molecular attributes was elegantly extended by R.B. Meyer [11] to the splay and bend deformations. The molecular vector properties he considered were the electric dipole moments, along and transverse to the major molecular axis, which couple respectively to the splay and bend deformation via the flexoelectric mechanism. The resulting free energy implies ground states in which the splay and/or the bend deformation do not vanish. Such ground states can be stabilized by the appearance of the twist deformation, despite the assumed achirality of the molecules, for geometrical reasons, as neither a state of constant splay nor one of constant bend can fill space. It was in this pioneering work by R.B. Meyer that nematics with spontaneous twist and bend deformations (i.e., the $\mathrm{N_{TB}}$ state[12,13], along with states having spontaneous splay or with both, splay and bend, stabilized by twist deformations [11]) were theoretically predicted; in that sense Meyer’s proposal is considered one of the very early examples of what has presently grown to the broad subject of “emerging chirality” in liquids and in liquid crystals[12,13]. Naturally, all these spontaneous deformations proposed by Meyer, being based on the elasticity theory for uniaxial, apolar, achiral nematics, conform to the length-scale restrictions implied for the validity of the continuum description.

The state with spontaneous twist and bend predicted by R.B. Meyer has the nematic director **n** roto-translating at constant pitch $p_{TB}$ along a fixed axis, e.g., the Z axis, only here the director does not remain perpendicular to that axis, as in the $\mathrm{N^*_U}$ phase, but forms a constant angle $\theta$. The magnitude of the bend is given by $b = (\pi/p_{TB}) \sin 2\theta$ while the magnitude of the twist deformation is related to the same parameters $p_{TB}$, $\theta$, in the combination $|t| = (2\pi/p_{TB}) \sin 2\theta$, with both signs of the twist being physically equivalent due to the intrinsic achirality of the $\mathrm{N_U}$ phase. Accordingly, the average twist in an unbiassed macroscopic sample vanishes. Similarly, the average bend over a full helical pitch vanishes. It is here stressed that the bend vector $\boldsymbol{b}(Z)$ and the twist $t$ are attributes of the deformation and not of the local symmetry of the elastically deformed phase ($\mathrm{N_U}$ deformed to $\mathrm{N_{TB}}$). The $\mathrm{N_{TB}}$ helical deformation is geometrically identical to that of the $\mathrm{N_U^*}$ phase; the difference is in the angle $\theta$. In that sense, the $\mathrm{N_{TB}}$ can be considered as intermediary between two extremes, the unperturbed (uniform) $\mathrm{N_U}$, where $\theta = 0$, and the $\mathrm{N_U^*}$, where $\theta = \pi/2$.

Further applications of the Frank-Oseen theory have led to predictions that were proven quite relevant to present day ferroelectric uniaxial nematics [14,15]. Long before the recent experimental discovery of nematic ferroelectric nematic phases ($\mathrm{N_F}$), Khachaturian [16,17] suggested that a stable state of a ferroelectric nematic with the local spontaneous polarization along the (local) uniaxial director **n** would be spontaneously twisted with constant pitch, similar to the $\mathrm{N_U^*}$ only with the apolarity symmetry (**n** equivalent to **-n**) lifted. Such deformation implies vanishing net spontaneous polarization over the helical pitch-length. Fifteen years later, H. Pleiner and H.R. Brand [18], pointed out that a polar uniaxial nematic phase would develop spontaneous splay deformations based on the Frank-Oseen nemato-elasticity. The ferroelectric nematics discovered [15,19–21] were found experimentally to show domain structures with splay deformations as well as twist deformations of the nematic director field on an elasticity-operative length scale. In all cases, the absence of intrinsic molecular chirality implies that twist deformations of opposite handedness come with equal probability.

Viewed retrospectively, the undoubted success of the elasticity theory of uniaxial nematics (polar or apolar, chiral or achiral) may have created the notion that all the modulations in nematics can be accounted for by elastic deformations. This notion was shattered with the experimental discovery of nano modulated nematics, initially in symmetric, achiral, odd-spacer dimers [22–24].

## 4. Entropy driven molecular-scale modulations in nematics.

A nematic phase, that was eventually shown to be nano-modulated with broken mirror symmetry despite the achirality of the constituent molecules, was definitively identified in odd-n CB-n-BC dimers for the first time in 2010 [22]. The same phase had been misidentified[1] as a smectic some years before [26], after having been identified as a biaxial nematic in 1991 (see ref [25]). Initially termed $N_X$ in the early reports of its discovery, the lower temperature nematic phase of the odd-n CB-n-BC dimers was subsequently claimed to be a twist-bend nematic, disregarding the length scale of the modulation (well below the applicability of the elastic continuum theory) and without any consideration of the local symmetry. In fact, the local symmetry was (falsely) inferred to be that of a uniaxial nematic with symmetry axis/director $\boldsymbol{n}$ to comply with the hasty assignment of the $N_X$ as an $N_{TB}$. That assignment was based only on (a) the well-established experimental fact that the new phase showed clear signs of chiral domains and (b) the existing theoretical proposals— first described by R. B. Meyer [11]— that a uniaxial and apolar nematic could have a stable state with spontaneous twist and bend elastic deformations.

---

[1] A history of the misidentifications of the $\mathrm{N_X}$ phase is published in Section 6. *History of the $N_X$ phase and its modeling*. in the Appendix of “Setting things straight by twisting and bending?” in [25].

Unfortunately, the $N_{TB}$ misnomer prevailed in the literature following the discovery of the $N_X$ and continues to be widely used in the present, to describe a phase that has nothing to do with the theoretical proposals by R.B. Meyer and others that followed, neither with nemato-elasticity and twist and bend deformations deriving therefrom, nor with the local phase symmetry assumed therein. In fact, molecular theory[27] and computer simulations [28–32] showed conclusively that the molecular length-scale modulation is an entropic effect, the chiral symmetry breaking is a result of the efficient packing of the (achiral) bent molecules in configurations that are chiral and that the local symmetry of the phase is $C_2$. The phenomenon of chiral symmetry breaking was already well known two decades before, from the various configurations of achiral bent-core molecules in the so called “banana smectics” [33–35] (see example in fig 2).

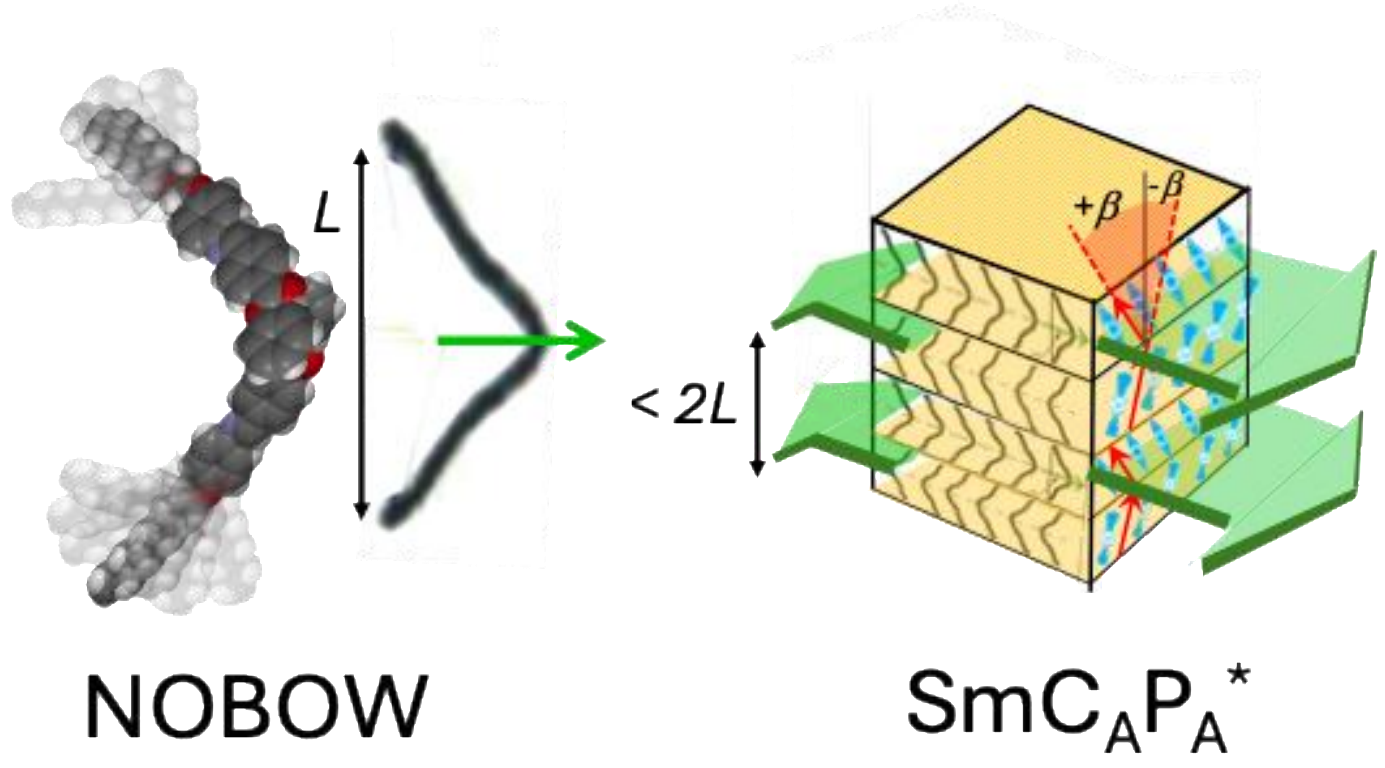

**Figure 2. Achiral bent-core NOBOW mesogen.** The example $S_{C_AP_A}$ exhibits polar packing of the bow-shaped molecules and together with tilt, yields a phase with form chirality. Sequencing tilt and polarity in smectic strata generates racemic and homogeneously chiral domains that spontaneously break mirror symmetry [33].

Accordingly, in the $N_X$ phase there is no nematic director $\boldsymbol{n}$ to twist or bend, elastically or otherwise; instead, there is a polar director, here denoted by the unit vector $\boldsymbol{m}$, identified with the local $C_2$ symmetry axis. In the unperturbed state, this axis undergoes constant-pitch (of a few molecular lengths in magnitude) roto-translations remaining perpendicular to a fixed direction, here denoted by $\boldsymbol{h}$. The overall achirality of the unbiassed system leads to balanced populations of domains with opposite handedness of the helices describing the modulation of $\boldsymbol{m}$. Obviously, the polarity of the phase is averaged out over one pitch length in any of these enantiochiral domains.

These properties are fully described by the polar twisted nematic ($N_{PT}$) model, first proposed by detailed molecular theory in 2016 [27] and confirmed by subsequent molecular simulations [30,32] (Fig.3). Notably, on any given plane perpendicular to the modulation axis $\boldsymbol{h}$, the $N_{PT}$ phase shows uniform polarity (except near the borders of the domain) and biaxiality. It thus embodies on a local scale two landmark theoretical predictions of deviations from the uniaxial apolar nematic $N_U$: biaxial nematics [36–38] and polar nematics [39–41]. Both deviations are present in the $N_{PT}$; they are, however, averaged out over one pitch length, yielding on average apolar and uniaxial domains of opposite chirality. It might be argued that unwinding the nanoscale-pitch primary helical structure of the $N_{PT}$ phase would produce a ferroelectric biaxial nematic; however, no such unwinding has ever been reported. On the contrary, external stimuli (applied fields and surface anchoring) conventionally used for LC manipulation appear to have marginal effects on the primary structure [42].

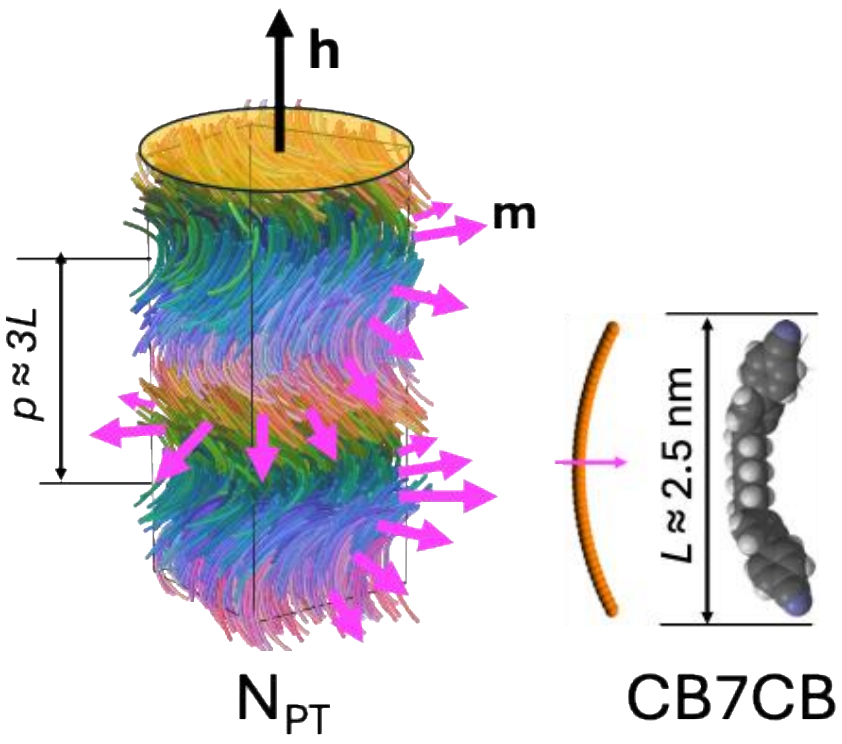

**Figure 3. Local molecular organisation in the $N_{PT}$ phase.** The polar director $\boldsymbol{m}$ roto-translates, remaining perpendicular to the helix axis $\boldsymbol{h}$. The periodicity (pitch) of the structure spans a few molecular lengths. The illustration is from a snapshot of the simulations of hard bent tube particles in ref. [32].

The $C_2$ local molecular order of the $N_{PT}$, for molecules of $C_{2v}$ symmetry, is quantified up to second rank by means of eight independent order parameters [27,31]: one polar, first rank, order parameter showing strong polar alignment of the $C_2$ molecular axes along $\boldsymbol{m}$, two “chiral”/pseudovector, and five second rank. In contrast, the ordering of such molecules in the uniaxial $D_{\infty h}$ nematic is quantified by at most two independent second rank order parameters. Consequently, the false identification of the $N_X$ with the twist-bend nematic phase, in addition to the two orders of magnitude discrepancy in length scale, imposes a severely flawed description of the local molecular ordering of the experimentally found nano-modulated nematics. Of course, if the local symmetry and the modulation length scale are completely removed from any kind of description of the modulated nematics, then what is left is only the symmetry of the modulation: something (be it $\boldsymbol{n}$, or its projection on the plane normal to the modulation axis, or the polar director $\boldsymbol{m}$) roto-translates tracing a helical pattern. Thus, the *modulations* of the $N_U^*$, the $N_{TB}$ and the $N_{PT}$ are obviously of the same symmetry. But it would take ignoring all the other essential features to claim that these three *phases* are of the same symmetry.

## 5. Elastic deformations of nano-modulated nematics.

The ground state of an unbiassed $N_{PT}$ consists of uniformly aligned helical primary structures (i.e. of constant, molecular length-scale, pitch $p$ and helix axis $\boldsymbol{h}$; Fig 3) in equal numbers of coexisting opposite-handedness domains. This automatically (i) introduces the lateral size of the domains as a basic thermodynamic factor and (ii) implies the existence of transition regions/walls separating the domains of opposite handedness and of defects at the intersections of the walls. The possible elastic deformations of the primary structures refer to length scales exceeding the helical pitch length $p$ by orders of magnitude. Over such length-scales, the structure is uniaxial and apolar, with its direction represented by the helix-axis unit-vector $\boldsymbol{h}$**.** The possible deformations of $\boldsymbol{h}$ are, therefore, analogous to those entering in eq(1), i.e. splay, twist and bend, including combinations such as twist & bend etc. As the “segments” (uniaxial and apolar pieces of the primary structure extending over lengths $l \gg p$) represented by $\boldsymbol{h}$ are intrinsically chiral, a twist-chirality coupling is present, promoting spontaneous twist deformations of either handedness.

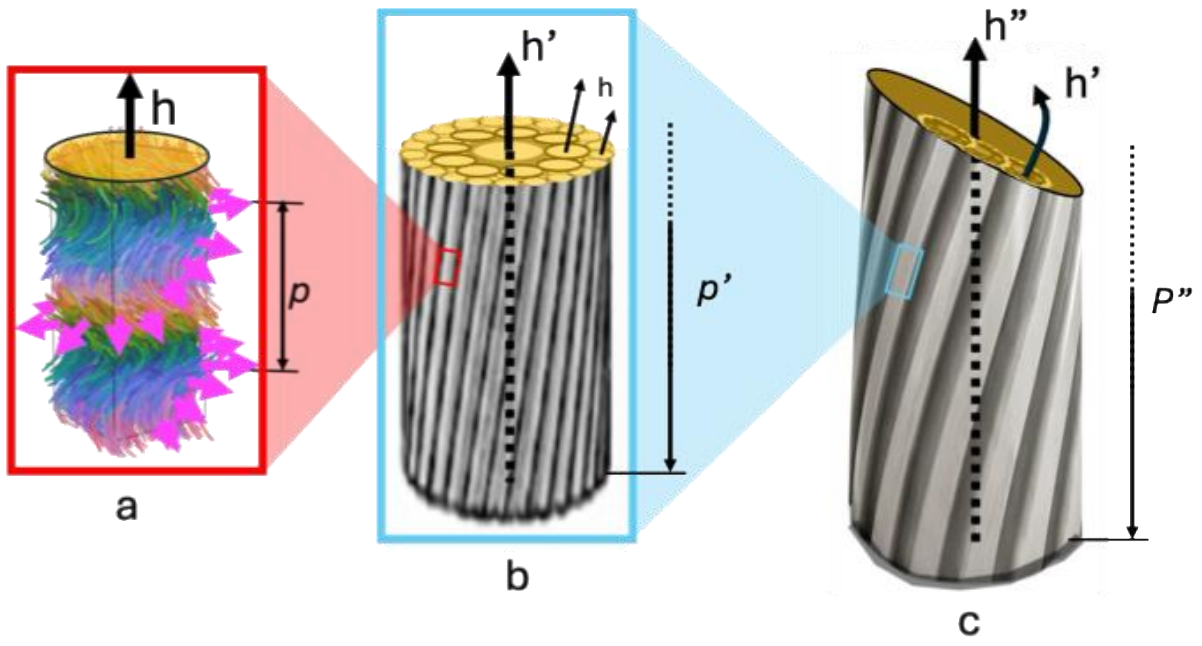

**Figure 4. Hierarchy of possible $\mathbf{N_{PT}}$ structures generated by elastic deformations of the helical axis $\boldsymbol{h}$ of the primary $\mathbf{N_{PT}}$ structure.** **a.** $\mathrm{N_{PT}}$ primary modulation $p \sim 3L$ (inset). **b.** A bundle of tubules whose internal structure is identical to **a**, twisted about a fixed axis h’ with a much larger pitch $p'$ than the pitch $p$ of the primary $\mathrm{N_{PT}}$ modulation; **c.** A possible further distortion with $p'' > p'$ produced by deformation of the axis $\boldsymbol{h}'$ about an axis $\boldsymbol{h}''$.

Due to the presence of walls between domains of opposite handedness, the “surface terms” in eq (1) are expected to contribute significantly. There are, however, very important differences with the elasticity of a uniaxial nematic that render a free energy expression with the simplicity of eq(1) inadequate for the description of $\mathrm{N_{PT}}$ elasticity. First, any of the three possible fundamental elastic deformations of $\boldsymbol{h}$ imply deviations of the constant-$\boldsymbol{m}$ layers from planarity as well as deviations of the pitch of the primary structure from its equilibrium length $p$. These deviations are, in turn, dependent on the lateral size of the primary structure. Thus, the energetic cost of each of the elastic deformations (the counterpart of the elastic constants in eq(1)) depends on the stiffness of the primary helical structure and on its spatial extent in the lateral directions. The latter has been estimated from NMR experiments [43] to be on the order of $\mu$m, in accord with optical observations [22]. Furthermore, the balanced coexistence of domains of opposite handedness forces the intimate correlation between their deformations to yield a space filling, overall achiral, pattern within the sample and in compliance with the conditions at its boundaries. This imposes sample-size dependent restrictions on the geometry and dimensions of the alternating-chirality elastic deformations. For illustration purposes, one can picture a segment of a domain of given handedness as a bundle of primary structure tubules, with each tubule described by its own h-axis (see figure 4). Then, the elastically deformed bundle would contain a collection of tubules with their h-axes following different patterns in space, for example figures 4 (b) and (c).

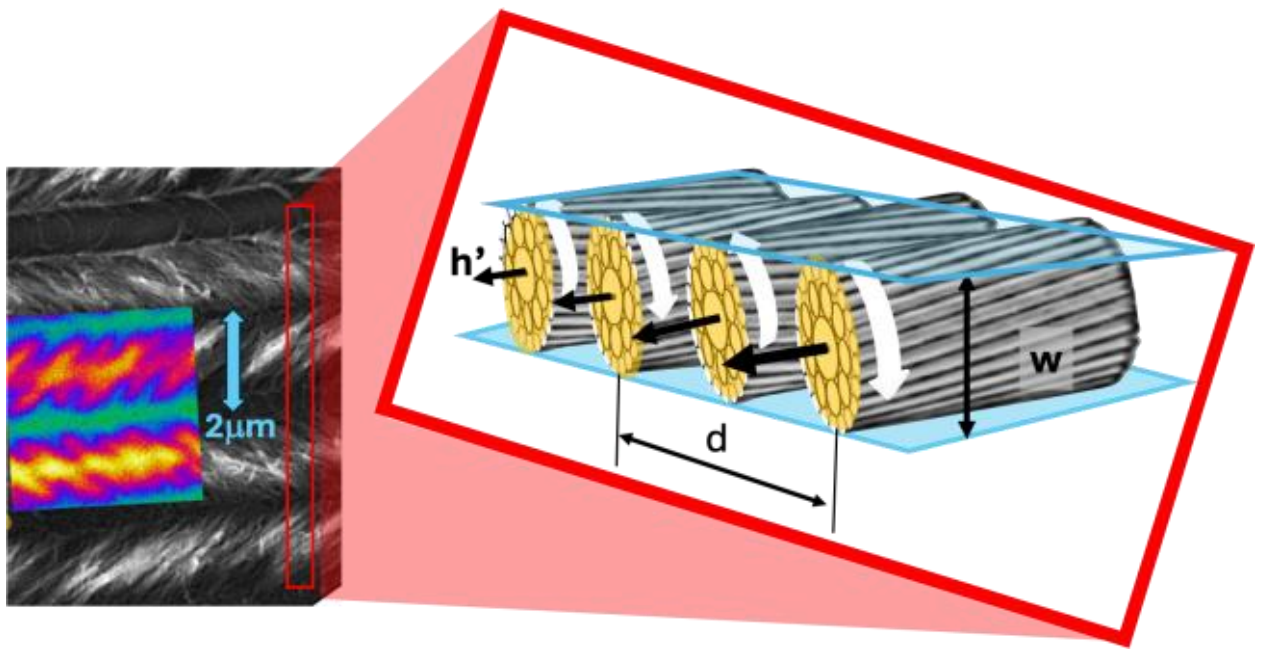

**Figure 5. Confinement of $N_{PT}$ in cell with gap $w$.** Arrangement of bundles between parallel plates with a gap $w$ of a few μm. The alternating handedness of the bundles, with their effective diameter imposed by the gap $w$ (inset), provide a simple rationalization of the observed relation , $d = 2w$, between the periodicity $d$ and the spacing $w$, illustrated in the excerpt from Fig.3c reported by Panov et al. [44].

One of the first observations [22] on the $N_X$ was the formation of alternating-chirality stripes in a sample between glass plates; the spatial periodicity $d$ of alternating stripes being equal to twice the gap $w$ (varied within a range of a few μm) between the plates. This observation is readily interpreted in terms of a parallel succession of elastically deformed bundles of opposite chirality whose lateral dimensions are set by the glass-plate spacing (see figure 5). This is in accord with direct observations of a hierarchy of structures, with repetition lengths ranging from the nano-scale up to micrometres, growing in one dimension and configured, with alternating chirality, laterally to the growth dimension [44].

In summary, the description of elasticity in the $N_{PT}$ entails accounting simultaneously for

1. the possible fundamental deformations of the helix axis of the individual primary structures (splay, twist and bend);
2. the coexistence of opposite chirality domains in the undeformed state, implying the presence of walls and defects;
3. the determination of the equilibrium lateral size and spatial configuration of the enantio-chiral primary structures in the undeformed sample;
4. the constraints imposed by the variation of the primary-structure helical-pitch because of the fundamental deformations (this is lateral-dimension dependent);
5. the packing of the elastically deformed structures subject to the boundary conditions of the sample and the constraint of its overall achirality.

By contrast, the $N_{TB}$ elasticity is trivial: the phase itself is the result of spontaneous elastic deformations (twist, of either handedness, and bend) of a locally uniaxial and achiral nematic.

Lastly, the simple Frank-Oseen formulation of elasticity, extended with the inclusion of spontaneous polarisation is quite adequate to describe spontaneous elastic deformations in uniaxial ferroelectric nematics ($N_F$): the phase is locally uniaxial and is polar along the director $\boldsymbol{n}$ (which therefore remains a full rotational symmetry axis), and the deformations identified experimentally are indeed in the length scale applicable to an elastic continuum.

## 6. Epilogue

The nano-modulated nematic phase, described by the $N_{PT}$ model, is an entirely different nematic. The only common feature it has with the uniaxial nematic, $N_U$, is the uniformity of molecular positions. There are vast differences in the symmetry of orientational order and in the description of elasticity. Thinking of the nano-modulated nematics simply by miniaturizing $N_U$ models and tools leads to a series of inconsistencies absurdities and confusion. In addition to molecular theory and simulations, this conclusion is reinforced by alternative approaches. In particular, Pleiner and Brand [44] emphasize that a nano-modulated nematic cannot immerge in the context of a continuum description and Kats [45] uses Landau phenomenology to demonstrate that order parameter condensation at finite wave-vector leads to the $N_{PT}$ phase.

The $N_{PT}$ elastic deformations can accommodate, on a much longer than nanometer length scale, modulations that combine twisting and bending of the primary helix axes $\boldsymbol{h}$, but this comes with a lot of other considerations and restrictions, in contrast with R.B. Meyer’s spontaneous twist-bend state of the $N_U$ director $\boldsymbol{n}$. The miniaturized $N_{TB}$ description of the $N_X$ in odd-n CB-n-BC dimers trivially dismisses the richness of hierarchical, elasticity-generated structures that can be observed experimentally in the nano modulated nematic phase. On the other hand, standard $N_U$ elasticity is suitable for the description of modulations in the ferroelectric nematic phase ($N_F$) wherein the local symmetry remains uniaxial and the deformation length-scale is well with the elastic regime.

Unlike the primary (undeformed) $N_{PT}$ structure, which is insensitive to the application of fields, anchoring conditions etc, the elastically deformed bundles of $N_{PT}$ tubules, (fig 4) with pitches $p', p''$ on the order of μm, are readily responsive to such stimuli as they address the deformations of the primary helix axis h (which is uniform in the unperturbed state). In other words, the optical effects etc, observed as response to applied stimuli involves the elastic deformations of the $N_{PT}$, not its primary (nanoscale) modulation structure.

## Abbreviations

The following abbreviations are used in this manuscript:

| | |
| --- | --- |
| LC | Liquid Crystals |
| $N_X$ | Nematic with unknown structure |
| $N_{TB}$ | Twist Bend Nematic |
| $N_F$ | Ferroelectric Nematic |
| $N_{PT}$ | Polar Twisted Nematic |
| $N_U$ | Uniaxial Nematic |
| $N_U^*$ | Chiral uniaxial nematic, Cholesteric Nematic |
| NMR | Nuclear Magnetic Resonance |
| $S_A$ | Smectic A |
| $S_C$ | Smectic C (synclinic) |
| $S_{C_A}$ | Smectic C Anticlinic |
| $S_{C_A P_A}$ | Smectic C Anticlinic, Polar Antiferroelectric |